\pdfoutput=1
\documentclass[10pt,twocolumn,letterpaper]{article}
\usepackage[T1]{fontenc}
\usepackage[utf8]{inputenc}
\usepackage{mathptmx}
\usepackage[margin=0.75in,columnsep=0.24in]{geometry}
\usepackage{amsmath,amssymb}
\usepackage{graphicx}
\usepackage{booktabs,tabularx,array}
\usepackage{xcolor}
\usepackage[font=small,labelfont=bf,skip=4pt]{caption}
\usepackage{enumitem}
\usepackage{microtype}
\usepackage{xspace}
\usepackage[numbers,sort&compress]{natbib}
\usepackage[colorlinks,linkcolor=black,citecolor=black,urlcolor=black]{hyperref}
\usepackage{url}

\setlist{nosep,leftmargin=*}
\newcommand{\pqn}{\texttt{pqn://}\xspace}
\newcommand{\code}[1]{\texttt{#1}}

\newcommand{\calmTail}{174}
\newcommand{\cpuPqn}{13.6}
\newcommand{\cpuTimes}{14}
\newcommand{\cpuVpn}{12.7}
\newcommand{\gapDiff}{0.0}
\newcommand{\gapHigh}{0.1}
\newcommand{\gapTail}{206}
\newcommand{\kexBytes}{6,282}
\newcommand{\kexBytesXp}{8,490}
\newcommand{\kexPqn}{0.66}
\newcommand{\kexPqnXp}{0.64}
\newcommand{\kexRate}{61}
\newcommand{\linkLoss}{0.10, 0.99 and 5.03}
\newcommand{\linkOver}{0.4}
\newcommand{\linkTail}{0.8}
\newcommand{\memPqnClient}{12}
\newcommand{\nmLarge}{1.1}
\newcommand{\nmSmall}{0.3}
\newcommand{\phaseKeys}{2.0}
\newcommand{\phaseOuter}{3.0}

\newcommand{\pqBytesX}{650}
\newcommand{\pqExH}{655}
\newcommand{\pqExM}{197}
\newcommand{\pqExX}{466}
\newcommand{\pqExtra}{455.7}
\newcommand{\pqHybQuic}{0.29}
\newcommand{\pqHybQuicCi}{0.21 to 0.38}
\newcommand{\pqHybTls}{0.33}
\newcommand{\pqHybTlsCi}{0.27 to 0.39}
\newcommand{\pqInner}{0.19}

\newcommand{\pqKemM}{94}
\newcommand{\pqKemX}{363}

\newcommand{\pqMlTls}{0.05}
\newcommand{\pqMlTlsCi}{$-$0.01 to +0.10}

\newcommand{\pqShare}{0.2}
\newcommand{\pqTlsBytesH}{2,272}

\newcommand{\pqTotal}{0.9}
\newcommand{\pqTripShare}{99}
\newcommand{\pqTrips}{450.9}
\newcommand{\pqWire}{0.45}
\newcommand{\ratioSmall}{84}
\newcommand{\ratioSmallCi}{83 to 85}
\newcommand{\ratioTlsHigh}{102}
\newcommand{\ratioTlsHighCi}{91 to 113}
\newcommand{\ratioTlsLow}{70}
\newcommand{\ratioTlsLowCi}{68 to 71}
\newcommand{\rotDuration}{163}
\newcommand{\rotTotal}{3,435}
\newcommand{\rttPqn}{6.1}
\newcommand{\rttQuic}{2.0}
\newcommand{\rttTls}{3.0}

\newcommand{\rustcVersion}{rustc~1.97.0}
\newcommand{\simBytes}{1.8 billion}
\newcommand{\simNetworks}{1,500}
\newcommand{\simRotations}{4.1 million}
\newcommand{\simSessions}{1 million}
\newcommand{\soakRotations}{384}
\newcommand{\tailHigh}{68}
\newcommand{\tailLow}{$-$32}
\newcommand{\tputCostLink}{9}
\newcommand{\tputFallHigh}{8}
\newcommand{\tputFallLow}{6}
\newcommand{\tputPqnFree}{1.1}
\newcommand{\tputPqnLink}{87}
\newcommand{\tputTlsFree}{17.7}
\newcommand{\tputTlsLink}{95}
\newcommand{\traceFar}{89}
\newcommand{\traceNear}{89}
\newcommand{\traceRotations}{3}
\newcommand{\traceShare}{10}
\newcommand{\versionAwslc}{1.20.0}
\newcommand{\versionMlkem}{0.3.8}
\newcommand{\versionQuinn}{0.11.12}
\newcommand{\versionRustls}{0.23.49}
\newcommand{\versionWtransport}{0.7.2}
\newcommand{\versionXwing}{0.1.1}
\newcommand{\warmPqnDirect}{94}
\newcommand{\warmPqnEighty}{81.08}
\newcommand{\warmTlsDirect}{46}
\newcommand{\warmTlsEighty}{80.78}
\newcommand{\warmVpnDirect}{118}

\newcommand{\locRust}{8,500}
\newcommand{\locJs}{580}
\newcommand{\testsRust}{85}
\newcommand{\fsmWalks}{20,000}

\title{\bfseries Beyond Hybrid TLS: Fail-Closed Post-Quantum Tunnels\\to Web Sites from an Unmodified Browser}
\author{Manuel Herrador\\[2pt]
\small University of Ja\'en, Department of Computer Science, Spain\\
\small \texttt{mherrador@ujaen.es}}
\date{}

\begin{document}
\maketitle

\begin{abstract}
Hybrid post-quantum key exchange has become common on the web, but the rest of the web's trust model is unchanged: a middlebox with a locally installed root can end TLS unnoticed, traffic keys live as long as their connection, and a server without post-quantum support quietly gets a classical connection. We present \pqn, which delivers individual web sites through a post-quantum tunnel that fails closed, from an unmodified browser. An extension and a local program open a pinned WebTransport connection that offers only X25519MLKEM768, run the pqIK pattern of Post-Quantum Noise over X-Wing inside it, and key an unmodified BoringTun tunnel with the result; keys change every 95 to 110\,s. Both ends' TLS exporters are sealed into the exchange, so an interceptor whose certificate the visitor was made to accept is caught before one byte of the page moves, and both ends learn of it: the server tells the visitor, sealed under its pinned key, which certificate it has and where the connection came from, and the visitor tells the server, sealed, what it had been given, so that the server's log names the cause. Two Tamarin models prove secrecy, authentication, hybrid security and the authenticity of both reports for one exchange, and, across consecutive epochs with retries, that there are never two keys for one epoch, that abandoned attempts never commit and that a stolen site key cannot take over a running session. Opening a site takes \rttPqn{} round trips against \rttTls{} for HTTPS; at 150\,ms, post-quantum cryptography accounts for about \pqTotal\,ms of the \pqExtra\,ms difference. A download over a 100\,Mbit/s link reaches \tputPqnLink\,Mbit/s against \tputTlsLink\,Mbit/s, and none of \rotTotal{} rotations broke a connection.
\end{abstract}

\section{Introduction}

An adversary who records encrypted traffic today can decrypt it once a cryptographically relevant quantum computer exists. Browsers have answered this ``harvest now, decrypt later'' threat for the key exchange: TLS~1.3 now combines X25519 with ML-KEM-768~\cite{rfc10024,fips203}, and by the end of 2026, 73\,\% of HTTPS connections to one large content network used post-quantum key agreement~\cite{radar2026}. Where both ends support it and nobody ends the connection on the way, recorded traffic stays confidential even against a future quantum computer.

That condition is the weak point. Hybrid TLS changes the key exchange and nothing else, so four gaps remain for a site that wants to give a particular audience strong guarantees, such as a law firm's portal or a research group's data service.
\emph{Silent fallback and interception.} If either end lacks the hybrid group, TLS agrees on a classical one, and the browser shows no difference. Products that end TLS with a root certificate installed on the user's machine are common: one study found them in 4 to 11\,\% of connections, often with weaker security than the browser would have negotiated, and noted that browsers skip key pinning whenever a chain ends in such a root~\cite{durumeric2017}. When interception is noticed at all, neither the visitor nor the site learns more than that something failed.
\emph{Identity.} Any certificate authority can vouch for any site, and certificates still carry classical signatures; post-quantum ones make the handshake several times larger~\cite{rahul2026quic}.
\emph{Key lifetime.} TLS~1.3 updates traffic keys by a hash ratchet, not by a new key exchange~\cite{rfc8446}, so the secret behind a connection lives as long as the connection.
\emph{Confinement.} A page delivered over a protected channel can still open connections around it, through WebRTC for instance, and reveal who reads it.

Post-quantum tunnels exist, but they protect whole machines and expect a VPN client, administrator rights or a coordination point: Post-Quantum WireGuard~\cite{hulsing2021}, Rosenpass~\cite{rosenpass}, PQConnect~\cite{bernstein2025}, and our own PQP2P~\cite{herrador2026} all work below the browser (Table~\ref{tab:related}). None of them is a property of a web \emph{address} that a visitor can open with an ordinary browser, and the operator of one site cannot ask visitors to install a VPN.

This paper asks whether the operator of a site with one rented server, and a visitor with an unmodified browser, can have a channel that is post-quantum from its first byte, that nobody on the way can downgrade or end unnoticed, that pins the site's hybrid identity, renews its keys at least every two minutes, keeps its keys away from web pages, and fails closed. We present \pqn, which answers yes for Chrome and Edge, and we measure what it costs. Our contributions are:
\begin{itemize}
\item an analysis of what hybrid TLS leaves open for an individual site, as a threat model with seven adversaries and six goals (\S\ref{sec:threat});
\item the design of PQN/1 (\S\ref{sec:design}): a pinned WebTransport carrier that offers only X25519MLKEM768; the pqIK pattern of Post-Quantum Noise~\cite{angel2022} over X-Wing~\cite{xwing} with both ends' TLS exporters sealed into it; an unmodified BoringTun tunnel keyed by the result; epochs of at most 120\,s with an overlap of 30\,s, started only by the client; per-site loopback origins confined twice, by a connection allowlist and by the extension itself; and a failure state machine with 33 error codes, one terminal state and no fallback;
\item \emph{interception detected before one byte, and reported to both ends} (\S\ref{sec:e103}): a refusal that tells the visitor, authenticated by the site's pinned key, which certificate the site has and where the intercepted connection came from, and a sealed answer that tells the site what the visitor had been given, so that its operator learns whether the key file was changed or the server's TLS key was taken; to our knowledge no deployed protocol gives both ends this before any data flows;
\item a symbolic analysis in Tamarin~\cite{tamarin} of the key exchange with both reports, and of the chain of epochs with retries and commits, with an explicit account of what stays outside the proofs and what checks it instead (\S\ref{sec:security});
\item a source-available implementation for Chrome and Edge on Windows and Linux and for a Linux server (\S\ref{sec:impl}), and an evaluation against HTTPS, QUIC and a classical VPN with 95\,\% confidence intervals, interference tests and long runs with the real timing (\S\ref{sec:eval});
\item an experiment that separates the cost of post-quantum cryptography from that of the protocol (\S\ref{sec:pqcost}), and the lessons we draw (\S\ref{sec:lessons}).
\end{itemize}
We do not claim new cryptographic primitives, anonymity (the server sees its visitors' addresses), protection against malware on the visitor's computer, or a replacement for TLS on the open web. The experimental variant with ML-KEM-1024 is our own construction and has not been reviewed (\S\ref{sec:limits}).

\section{Background}
\label{sec:background}

\paragraph{Hybrid KEMs.} ML-KEM, standardised as FIPS~203~\cite{fips203}, is NIST's primary post-quantum key encapsulation mechanism. A hybrid KEM combines it with a classical one so that the result stays secure as long as either holds. X-Wing~\cite{xwing,xwingdraft} combines ML-KEM-768 with X25519 by hashing both shared keys together with the X25519 ciphertext and public key, but not the ML-KEM ciphertext, which is safe because ML-KEM-768 is ciphertext second-preimage resistant; the proof covers exactly this pair. Its public key has 1,216 bytes and its ciphertext 1,120.

\paragraph{Post-Quantum Noise.} Noise~\cite{noise} builds key exchanges from Diffie-Hellman operations; WireGuard~\cite{wireguard} uses its IKpsk2 pattern, which can mix a 32-byte pre-shared key into its keys. Angel et al.~\cite{angel2022} replace the Diffie-Hellman operations by KEMs and prove the resulting patterns secure in the fACCE model against quantum adversaries. In pqIK the initiator knows the responder's static key and sends, in its first message, an encapsulation to that key, an ephemeral KEM key and its own static key; the responder answers with encapsulations to the ephemeral and to the initiator's static key. The responder is authenticated after the second message, the initiator after the first message that the initiator sends under the final keys.

\paragraph{WebTransport.} WebTransport over HTTP/3 opens a session inside a QUIC connection~\cite{rfc9000,rfc9114,webtransport} and offers reliable streams and unreliable datagrams~\cite{rfc9221}. QUIC encrypts with TLS~1.3, and both ends of a TLS session can derive the same value from it, the exporter, which no third party learns~\cite{rfc8446,rfc9266}.

\paragraph{Browser extensions.} A Chrome extension cannot implement an address scheme or open UDP sockets. It can start a program on the user's computer through native messaging, which exchanges JSON messages of at most 1\,MB from the program to the browser~\cite{nativemessaging}, and it can add headers to the requests of a single tab. Since version 152, Chrome honours the \code{Connection-Allowlist} response header, which limits every outbound connection of a document, WebRTC included, to a list of origins~\cite{allowlist,allowlistchrome}.

\section{Threat Model and Goals}
\label{sec:threat}

\paragraph{Setting.} An operator runs a web site behind a server program on a rented server (VPS) and publishes a small key file on a static web host. A visitor uses Chrome or Edge, version 152 or newer, with our extension and two local programs that need no administrator rights. A \pqn link names the site and, optionally, the fingerprint of its keys.

\paragraph{Adversaries.} We consider seven: (A1) a quantum recorder who stores all traffic now and breaks X25519, or any other classical public-key primitive, later; (A2) an active network adversary on any path, including a middlebox that ends TLS with a root certificate the operating system trusts, who can observe, drop, delay, replay, inject and modify packets; (A3) a hostile web site open in the same browser; (A4) another browser profile or extension on the same computer; (A5) another user of the computer; (A6) a hostile or taken-over \pqn site that attacks its visitors; and (A7) hostile visitors of the server. Out of scope are malware that runs as the visitor, a taken-over browser, operating system or server, global traffic analysis, anonymity, and networks that block UDP entirely.

\paragraph{Goals.}
(G1)~\emph{No downgrade:} every byte of a page travels under hybrid post-quantum keys, or nothing travels, and every failure ends in its own error code.
(G2)~\emph{No unnoticed interception:} a party that ends the outer connection, even one whose certificate the client accepts, is detected before any byte of the page, and both ends learn authentically what the other saw.
(G3)~\emph{Pinned identity:} the site's hybrid keys are pinned per site and browser profile, and a change stops everything until the user removes the pin.
(G4)~\emph{Short-lived keys:} no key is used to send for more than 120\,s or kept for more than 150\,s.
(G5)~\emph{Confinement:} keys exist neither in web pages nor in the extension; a page reaches its own site and nothing else; no other tab, site, profile or user can use a visitor's tunnel.
(G6)~\emph{Unlinkability by keys:} a site cannot recognise a returning visitor by key material, unless it is a private site that admits only listed visitors.

\section{Design}
\label{sec:design}

\begin{figure*}[t]
\centering
\includegraphics[width=\textwidth]{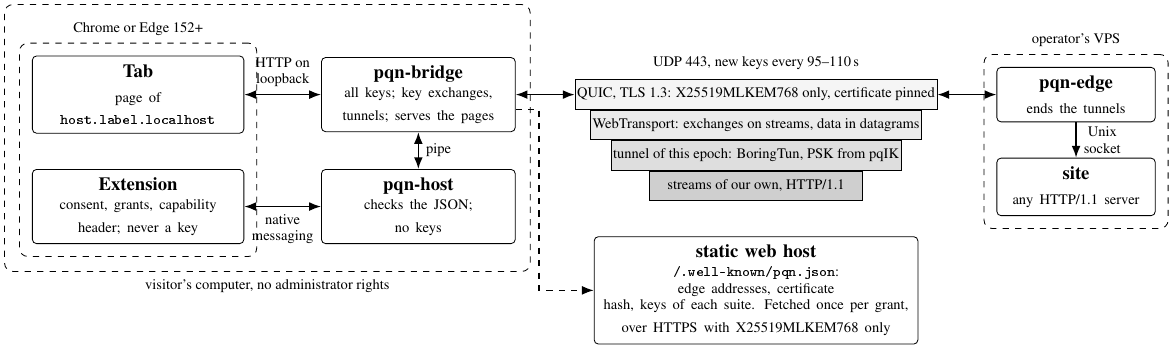}
\caption{The parts of \pqn and the layers of a page load. The extension never sees a key; the bridge holds all keys of a visitor; the edge forwards to one site on its own machine. Only UDP port 443 is used on the network.}
\label{fig:arch}
\end{figure*}

\subsection{Overview}

Figure~\ref{fig:arch} shows the five parts. The \emph{extension} catches \pqn links, asks the visitor for consent and ties each grant to one tab. The \emph{host} is started by the browser through native messaging; it checks the extension's JSON messages and passes them on as typed binary messages. The \emph{bridge}, started by the host, holds every key, runs the tunnels and serves each site's pages on a loopback address. On the server, the \emph{edge} ends the tunnels and forwards their streams to the \emph{site}, any HTTP/1.1 server on the same machine. A page load passes through HTTP/1.1, our stream layer, a tunnel for the current epoch, WebTransport datagrams, and QUIC over UDP. Key exchanges travel on WebTransport streams beside the data.

\subsection{Addresses and Key File}

A link has the form \code{pqn://[fingerprint@]host[/path]}. The bridge fetches the key file \code{/.well-known/pqn.json} from the site's static web host over HTTPS: TLS~1.3 with X25519MLKEM768 as the only group and built-in roots, ignoring the system's certificate store and proxy settings and following no redirects. The file lists one to eight public addresses of the edge, the SHA-256 hash of the edge's self-signed certificate, and one X-Wing key and one X25519 key for each suite. The fingerprint is the first 32 bytes of SHA-512 over a label and all keys in suite order, so nobody can add, remove or swap a suite. The file needs no protection of its own: whoever changes it can only make the connection fail, because the keys must match a pinned fingerprint and the edge must prove that it holds them.

The bridge knows a site in one of three ways: by a fingerprint in the link, by a pin saved in an earlier visit, or, at first contact, only by the web certificate of the static host. The first two are strong. The third is weaker and never silent: the visitor has to tick that they trust the site without a fingerprint, the bridge refuses a grant without that tick (E210), and a setting refuses first contact altogether. A pin is saved only after the edge has completed a key exchange, and is never replaced automatically.

\subsection{Outer Connection}

The bridge opens a WebTransport session to one of the edge's IP addresses, so no server name crosses the network. TLS~1.3 is the only version, X25519MLKEM768 the only group, and there are no session tickets and no early data; the certificate is accepted only by its hash. No code for any other way to connect exists. Both ends derive a 32-byte exporter from the TLS session. Datagrams carry tunnel packets and nothing else; streams opened by the client carry key exchanges and nothing else. Only the client starts anything, and this is structural, not a convention: the client grants the edge no bidirectional stream at all (QUIC's \code{initial\_max\_streams\_bidi} is 0) and only the three one-way streams that HTTP/3 itself needs, and no message has a form the edge could send first. So rotations never cross, and an edge, or someone who took it over, cannot push a key, an epoch or a page. Every UDP payload has at most 1,200 bytes, so path MTU discovery is off and its probes give an observer nothing to recognise.

\subsection{Key Exchange}

\begin{figure}[t]
\centering
\includegraphics[width=\columnwidth]{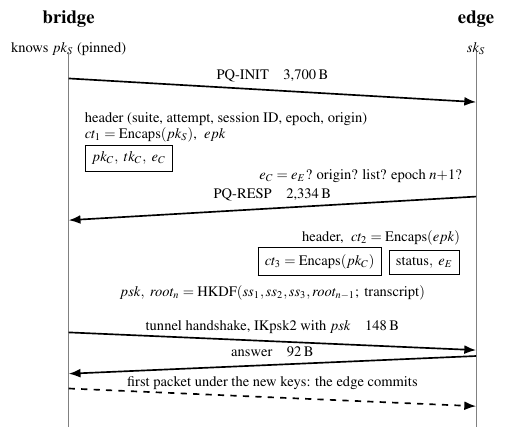}
\caption{One key exchange (PQ-INIT, PQ-RESP) and the tunnel handshake keyed by its result. $\mathrm{Encaps}$ is X-Wing; boxes are sealed under the keys mixed so far. $e_C$ and $e_E$ are the TLS exporters of the client and the edge.}
\label{fig:exchange}
\end{figure}

Each epoch begins with an exchange in the pqIK pattern~\cite{angel2022} over X-Wing (Figure~\ref{fig:exchange}). PQ-INIT carries a clear header (type, suite, attempt number, padding mode, a random 16-byte session ID, the epoch number and the origin), an encapsulation to the site's static key, a new ephemeral key, and, sealed, the client's static KEM key, its X25519 tunnel key and its TLS exporter $e_C$. PQ-RESP carries an encapsulation to the ephemeral key, a sealed encapsulation to the client's static key, and, sealed, a status and the edge's own exporter $e_E$. All public values enter a running SHA-512 transcript hash; each shared secret enters a chaining key through HKDF-SHA-512 with its own label, and so does the root of the previous epoch, which chains the epochs together. Seals use ChaCha20-Poly1305 with the transcript as associated data. The exchange yields a 32-byte pre-shared key for the tunnel and a 64-byte root for the next epoch. With a 22-byte origin, PQ-INIT has 3,700 bytes and PQ-RESP 2,334.

An edge that cannot open PQ-INIT closes the stream without a word, so whoever does not know the site's keys learns nothing. Otherwise it answers, and its status says, in this order, whether the exporters differ, the origin is not its own, the client is not on its list, the epoch is not the next one, or the session belongs to other keys. Because the status is sealed under keys that depend on the site's static key, the client can trust it. If something in between ends the client's TLS session and opens another to the edge, $e_C\neq e_E$ (\S\ref{sec:e103}). The binding is a channel binding in the sense of RFC~9266~\cite{rfc9266}, used here not to authenticate but to make the outer layer's guarantees hold end to end.

\emph{Key domains.} Every secret comes out of the chaining key under its own label, and no label is a prefix of another. In the code each has its own type, so that the tunnel's pre-shared key can only enter the tunnel engine, the root only the next exchange and the report key only the report. The host that the browser starts is built on a crate without any cryptography; a lint fails if its dependency tree ever gains one.

The pre-shared key keys a fresh BoringTun~\cite{boringtun} instance for the epoch, whose Noise IKpsk2 handshake (148 and 92 bytes) runs over the same stream. BoringTun is used unmodified, and its classical X25519 handshake would still protect the traffic if our layer had a flaw. The two outer layers use different implementations of the hybrid key exchange: AWS-LC for TLS and RustCrypto for X-Wing.

A client's static keys are new for every grant, so a site cannot recognise a returning visitor by them (G6). A \emph{private} site admits only clients on its list; for it, the profile keeps one key pair per site, shown on the consent page so that the visitor can send its fingerprint to the operator.

The default suite is X-Wing. An experimental suite with ML-KEM-1024, shown to users as ``X-Wing-1024'', expands its seed with a different label and hashes the ML-KEM ciphertext and public key into its shared key as well, because X-Wing's argument for leaving them out covers ML-KEM-768 only. Its X25519 half keeps a strength of about 128 bits, so it is not a 256-bit hybrid. The user picks the suite on the consent page; there is no negotiation, and the other suite's byte in any message is an error.

\subsection{Interception Detected Before One Byte}
\label{sec:e103}

\begin{figure}[t]
\centering
\includegraphics[width=\columnwidth]{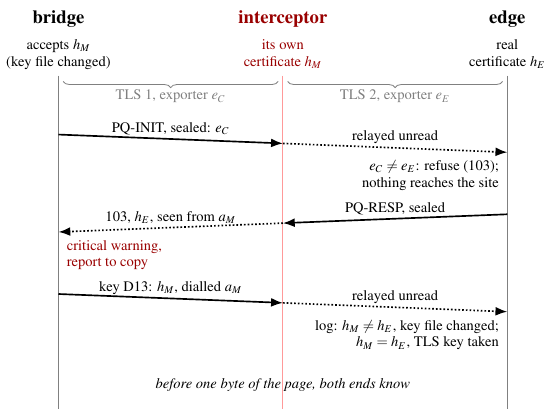}
\caption{E103. The interceptor changed the key file so that the bridge accepts its certificate $h_M$, ends that TLS session, and relays everything to the edge over a second one. It can read neither message of the exchange. The edge's refusal tells the visitor what the edge saw; the visitor's answer tells the edge what the visitor had been given.}
\label{fig:intercept}
\end{figure}

\begin{table}[t]
\centering
\caption{What an E103 tells the site's operator, from the two certificate hashes: the one the visitor accepted, $h_M$, and the edge's own, $h_E$.}
\label{tab:e103}
\small
\begin{tabularx}{\columnwidth}{@{}l>{\raggedright\arraybackslash}X@{}}
\toprule
Hashes & Diagnosis and remedy \\
\midrule
$h_M\neq h_E$ & The key file was changed at the web host, on the way, or before it was published; whoever changed it sits between visitors and the edge. Check the published file \\
$h_M = h_E$ & The edge's TLS private key is in other hands. Replace the certificate and publish the key file again \\
no answer & The interceptor dropped the visitor's report; the cause stays open \\
\bottomrule
\end{tabularx}
\end{table}

The key file names the edge's certificate by its hash, but the fingerprint covers only the site's keys. So whoever can change the key file, at the web host, on the way at first contact, or in the browser's own store of roots for that host, can make the bridge accept another certificate and end its TLS session, as a corporate proxy or a compromised host would. That is all it can do (Figure~\ref{fig:intercept}). It cannot finish the exchange, which is bound to the site's KEM key, and it cannot hide that it ended the session, because the exporters it would have to forward are sealed. The edge refuses with status 103 before anything reaches the site, and in the same sealed message tells the visitor two facts that only it knows: the hash of its real certificate, and the address from which the outer connection reached it, which is the interceptor's. The client then answers on the same stream with one message of 66 bytes, sealed under a key derived from the exchange (label D13): the certificate it had accepted and the address it had dialled. The interceptor relays both unread and unchanged, or drops them; it cannot forge either. The refusal costs 50 more bytes than a plain one, the answer one more message; accepted exchanges keep their sizes.

Both ends thus know, before a single byte of the page has moved, not only that the connection was intercepted but how. The browser shows a critical warning with the facts from both ends and a report the visitor can copy, and offers no way on: E103 is final. The edge writes one line in words and one as JSON, with the diagnosis of Table~\ref{tab:e103} and the interceptor's address. Nothing is sent to a third party. The visitor's half is authentic to its exchange but not proof of anything: anyone can play a visitor, run an exchange over an interceptor of their own and report what they like. One report is a lead, many from different places are evidence.

\paragraph{What a browser could do with it.} A browser that meets a bad certificate today can stop, but it cannot tell the visitor who stands in between, and the site never learns of it: an interceptor that ends TLS and opens its own connection looks to the server like one more visitor. E103 gives a browser what it lacks. It can show a critical interstitial that names the interceptor by its certificate and by the address the site saw, with no way past it, because these facts are authenticated by the site's pinned key and not by any certificate authority. Where the browser knows that the accepted root was installed locally, by an employer or a security product, it can name that as the likely cause without turning it into an exception. And it can tell the site: the visitor's half travels in band, before any data, sealed under the exchange, so the interceptor can drop it but can neither change it nor write one in an honest visitor's name, and the site needs no reporting endpoint. For a webmaster this is a new signal: interception of the site's own visitors, with the interceptor's address and the likely cause, in the site's own log as it happens.

\subsection{Epochs}

\begin{table}[t]
\centering
\caption{Timing of an epoch. Ages are measured with a clock that keeps running while the computer sleeps.}
\label{tab:timing}
\small
\begin{tabularx}{\columnwidth}{Xr}
\toprule
A rotation starts at a key age of & 95--110\,s, uniform \\
Last moment to send under a key & 120\,s \\
Keys are erased at an age of & 150\,s \\
The previous epoch still receives for & 30\,s \\
Retries of an unanswered exchange & after 1, 2, 4\,s (+25\,\%) \\
First exchange must finish within & 10\,s \\
Packets under one key, per direction & $2^{32}$ \\
\bottomrule
\end{tabularx}
\end{table}

Table~\ref{tab:timing} gives the timing. Only the client starts rotations, so two can never cross, and it starts each at a random moment, which gives an observer no beat to follow. Every attempt uses a new ephemeral key and a higher attempt number. The edge keeps the result of a valid PQ-INIT for epoch $n{+}1$ as a candidate, replaces it only with a higher attempt number, and commits to it on the first valid packet under its keys; from then on the old epoch only receives, for 30\,s. A confirmation packet is an empty packet under the new keys, which the client sends every 100\,ms until the edge answers; the edge answers every one, because a single lost answer would otherwise end an idle session. If no exchange gets through, the client stops sending at 120\,s and erases everything at 150\,s (E301). A restored snapshot of the server, after which packet counters could repeat, shows as a jump between the wall clock and the clock since boot, and ends every session.

Three invariants hold in every state: epochs are installed and committed in order and each once; epoch $n$'s keys depend on epoch $n{-}1$'s root; and a candidate becomes the edge's epoch only on the first packet under its keys, which only the client that ran that attempt can send, so until then the old epoch and root stay in force. The second theory of \S\ref{sec:model} proves them.

\subsection{Data Path}

A tunnel packet carries one packet of our stream layer, which multiplexes one HTTP connection per stream. Packets have at most 1,100 bytes and numbers that grow across epochs; losses are detected and repaired as in RFC~9002~\cite{rfc9002}. The layer has flow control but no congestion control, because QUIC underneath already controls every datagram and a second loop would fight with it. Each epoch has a replay window of 1,024 packets, and counters start at zero in every epoch, live only in memory and are never restored. Optional padding rounds packets up to 256, 512 or 1,120 bytes, or always sends 1,120.

\subsection{Browser Side}

The bridge serves every site at a loopback address of its own, \code{http://host.label.}\allowbreak\code{localhost:port/}, where \code{label} has 128 bits derived from a random secret of the browser profile and the site's fingerprint, and \code{port} is a random port that belongs to the profile. The label is not a credential, the capability below is; it keeps other pages from even naming the site's origin. A copied profile is the same profile, with the same label secret, pins and private-site keys, and two copies cannot run at once on one computer, because both want the profile's port. Each site thus gets a real origin of its own, separate from every other site and profile. A grant is the visitor's consent for one site, in one tab, for 15 minutes, one hour or eight hours, and comes with a random 256-bit capability. The extension adds it as a request header only in that tab, and for anything but the page itself only if the request comes from the same site. The bridge answers a request only with exactly one matching host and capability, a \code{Sec-Fetch-Site} of \code{same-origin} or \code{none}, and a GET, HEAD or POST without upgrade; it strips cookies, referrers and hop-by-hop headers on the way to the site, and headers that could outlive the visit or leave the tunnel on the way back.

Pages come from loopback, which browsers trust more than the Internet, so every answer carries a content security policy and \code{Connection-Allowlist:~(response-origin); redirects=allow; webrtc=block}~\cite{allowlist}, which limit the page to its own origin, WebRTC and connection hints included. Browsers before version 152 ignore that header, so every visit starts on a page of the bridge that tries to reach another local address; if it gets through, the grant ends before anything of the site is loaded (E406). Because the header is one vendor's, the extension confines the granted tab a second time by itself: rules of its own block every request and navigation of the page that does not go to its loopback origin, and a script that runs in the page's own world before any of its scripts removes \code{RTCPeerConnection} and its relatives, in every frame. A browser without the first layer is still refused, never served with the second alone; a test runs the second layer alone in a browser with the allowlist switched off.

Native messaging carries control messages only, never a key; the only secret it carries is the capability. The host parses the extension's JSON in a separate process without keys, which on Linux has neither network nor files, while the bridge can read only its own folder. All programs wipe memory before freeing it, write no crash dumps and refuse debuggers where the system allows that. Pins and private-site keys are stored encrypted under a key derived from a profile ID that only the extension's storage holds.

\subsection{Failure State Machine}

Every failure ends in exactly one of 33 error codes in five families: outer connection (E101--E107, for instance an unexpected certificate, a refused post-quantum group, interception, blocked UDP, stripped WebTransport or datagrams), identity and exchange (E201--E210), epochs (E301--E303), browser (E401--E407) and local programs (E501--E506). The codes are not a list but the edges of a state machine with one terminal state. Each code has one class, and the code does not compile with a code that has none: a \emph{terminal} code closes the session at once and erases every key; a \emph{retry} code drops the running attempt and, after a pause, tries the same epoch with the next attempt and a new ephemeral key; a \emph{local} code concerns a request or a local program and would close a session that got one. Closed is absorbing; no transition installs a key without a complete exchange of the running attempt; no retry sends; and no transition leads to a weaker connection, because the programs contain no code for one. Random walks through both state machines check these four properties after every step (\S\ref{sec:stress}).

\section{Security Analysis}
\label{sec:security}

\subsection{Symbolic Models}
\label{sec:model}

We wrote two theories for Tamarin~\cite{tamarin}. The first models one key exchange in full, with both halves of X-Wing and the outer TLS session; the second models the chain of epochs.

\emph{One exchange.} X-Wing appears as two KEMs, each a public-key encryption of a fresh key, combined by a hash of both keys, and a seal as symmetric encryption. The protocol binds the transcript as associated data of every seal; the model mixes the public parts of PQ-INIT into the first chaining key instead, which has the same effect: whoever changes them leaves the two ends with different keys. The adversary controls the network, can reveal any long-term key at any time, and has two further rules: one gives it every X25519 secret key, long-term or ephemeral, that ever exists, which models a quantum computer now or later; the other does the same for ML-KEM, which models a flaw in it. The outer TLS session is reduced to its exporter, a fresh value that both of its ends know; a connection either reaches the site, or something in between ends it and opens its own connection to the site, learning both exporters. The site commits on the client's first message under the new keys. Table~\ref{tab:lemmas} lists the properties. Tamarin~1.10 proves them without interaction, using eight lemmas on where each secret can come from and, for two lemmas, a fixed order in which to examine open goals; the whole run takes about 14 minutes on one core. It also finds a trace in which a client and a site complete an exchange, and one in which an intercepted client receives the site's report and the site the client's, so the model is not vacuous. As a check of the check, we removed the comparison of the exporters from the site's rule: Tamarin then finds, in 13 steps, a trace in which something in between ends the client's connection and the client accepts anyway.

\emph{The chain.} The second theory keeps the message flow, the chaining key and the checks of the code, and treats X-Wing as one ideal KEM, which the first theory justifies. It models the previous root mixed into each exchange, attempt numbers and retries with new ephemeral keys, the edge's candidate that only a higher attempt replaces and that commits on the first packet under its keys, and the tunnel's replay window, which enters as a restriction. The adversary may in addition reveal the ephemeral key of any attempt and the root of any epoch, as a snapshot of memory would. It models two consecutive epochs with two attempts each: the rules depend on the epoch number only through the root, and the first epoch's root is public, the worst case for an earlier epoch, so the results carry over to any epochs $n$ and $n{+}1$. With unbounded counters the prover unrolls the retry loop and the chain without end. Tamarin proves the properties of Table~\ref{tab:lemmas} for the chain without interaction in about 8 minutes on one core, with six lemmas on where secrets come from and five orders in which to examine open goals. A property of the form ``whenever X, then Y'' holds trivially if X never happens, so a separate run adds restrictions that only remove traces, among them a network that delivers messages as they were sent, and searches breadth-first: it finds traces in which the client installs an epoch's keys, the edge commits the first epoch, and the edge commits the second epoch on the first epoch's root. A search for a run in which a retry leads to a commit, or data flows under the second epoch, did not end within fifteen minutes; those runs are shown by the code, not by the model. A lesson cost us time: in Tamarin, ``the adversary knows $x$'' in a conclusion is not tied to what the adversary can compute, so every conclusion names reveals instead.

\begin{table}[t]
\centering
\caption{Properties proved in Tamarin. ``Unless'' lists the conditions under which a property is not claimed; ``break both'' means that both halves of X-Wing are broken, at any time for secrecy and before the end of the exchange for authentication. Reveals happen before the event unless marked ``ever''.}
\label{tab:lemmas}
\small
\begin{tabularx}{\columnwidth}{>{\raggedright\arraybackslash}X>{\raggedright\arraybackslash}p{0.36\columnwidth}}
\toprule
Property & Unless \\
\midrule
\multicolumn{2}{@{}l}{\emph{One exchange (first theory)}} \\
A client's key is secret (forward secrecy, hybrid) & site key revealed; break both \\
A client that accepts agrees with the site on session, exporter and key, and its outer connection reached the site & site key revealed; break both \\
A private site that commits agrees with the listed client, and its key is secret & client key revealed; break both \\
The site's E103 report to the client is authentic & site key revealed; break both \\
The client's report to the site is authentic: nobody in between writes one in an honest client's name & client key revealed; break both \\
\midrule
\multicolumn{2}{@{}l}{\emph{The chain (second theory)}} \\
Client and edge agree on key, previous root and attempt for each epoch, in either direction & site key, resp.\ client key revealed \\
Never two keys for one epoch; each epoch installed once & client key revealed (none for once) \\
An abandoned attempt never becomes the edge's key & client key revealed \\
No key repeats across sessions and epochs, so one replay window per key suffices & -- \\
A packet the edge accepts was sent by a client under that key & client key revealed \\
A stolen site key cannot take over a running session & site key revealed before the previous epoch; its root or ephemeral key revealed ever \\
Epoch keys are secret, and so is the next epoch's after a later theft of all long-term keys & as above, or all of site, ephemeral and client keys revealed ever \\
\bottomrule
\end{tabularx}
\end{table}

The secrecy properties tolerate a long-term key revealed after the exchange, because the encapsulation to the ephemeral key enters every key, and they tolerate any break of one half of X-Wing at any time, because every shared secret depends on both halves. A client's own key may be known: an adversary who knows it still lacks the secrets of the first two encapsulations. Knowing a client's key does not let anyone impersonate the site to that client, because the response is sealed under keys that depend on the site's static key.

\emph{What stays outside the proofs.} Time is not modelled: when to rotate, the 120 and 150\,s limits, the overlap, erasure and timeouts. The simulation of both state machines checks them for \simSessions{} sessions over hostile networks, and the real programs ran \rotTotal{} rotations with real or eight-fold timing. The failure state machine is checked by random walks with every code in every state. BoringTun is used unmodified and has its own analyses~\cite{wireguard}; only its replay window enters the model, and keyed by the epoch's pre-shared key it can only add protection. More than two epochs and two attempts rest on the argument above, on the simulation and on the code, whose rules do not depend on the epoch number except through the root. Padding, the inner streams and the second suite are covered by tests, anything below the outer exporter by the carrier tests, which play interceptors against the real TLS stack, and the browser by 25 tests in a real Chrome. Neither theory is a computational proof, and neither covers the implementation.

\subsection{Properties Beyond the Model}

\emph{Downgrade (G1).} The outer connection offers a single group and version, so there is nothing to downgrade, and a server or proxy without post-quantum support fails with E102. The suite byte is part of the transcript, the fingerprint covers all suites, and the client accepts only the suite chosen on the consent page.
\emph{Replay and ordering.} Packets older than the replay window or seen before are dropped; an exchange for any epoch but the next is refused, and a delayed exchange with a lower attempt number cannot replace a candidate.
\emph{Key lifetime (G4).} A simulation of the epoch state machines checks after every event, for a million sessions of up to ten minutes with random delay, reordering, duplication, blackouts and up to 60\,\% loss, that each end holds at most two epochs, that both ends hold the same keys for the same epoch number, that nothing is sent under a key older than 120\,s or without a key, and that no key exists after 150\,s (\S\ref{sec:stress}).
\emph{Hostile visitors (A7).} An edge that cannot open PQ-INIT answers nothing. Exchanges, sessions, streams and memory are limited per session, per source address and in total, and the edge runs as its own user in an empty network namespace with access to one Unix socket.

\begin{table*}[t]
\centering
\caption{The five worst cases, how \pqn defends against them, and the tests that play them against the real code.}
\label{tab:worst}
\small
\begin{tabularx}{\textwidth}{>{\raggedright\arraybackslash}p{0.17\textwidth}>{\raggedright\arraybackslash}X>{\raggedright\arraybackslash}p{0.13\textwidth}>{\raggedright\arraybackslash}p{0.2\textwidth}}
\toprule
Attack & Defence & Outcome & Tested by \\
\midrule
Something on the way ends, downgrades or strips the outer connection (A2) &
One group, one TLS version, the certificate pinned by its hash, no system roots; both exporters sealed into the exchange under the site's pinned key; no other code path. &
E101 to E107; nothing of the page is sent. For E103 both ends learn the cause. &
Carrier and browser tests with a relay whose certificate the client accepts and which passes every byte on (E103); both reports checked. \\
\addlinespace
A rotation leaves the two ends with different keys, or keeps an old key alive (A2) &
Only the client starts streams, by stream credit; the edge commits on the first packet under the new keys and accepts only the next epoch and higher attempts; both ends erase keys at 150\,s on their own. &
At worst 30\,s without data, then E301. &
Tamarin (two epochs); a million simulated sessions; random walks; the real programs with the real timing at 5\,\% loss. \\
\addlinespace
Another tab, site, profile or user uses the open tunnel (A3--A5) &
A 128-bit loopback name per site and profile; a 256-bit capability added only in the granting tab; \code{Sec-Fetch-Site}; a port owned by the profile or no start. &
E401 to E403, E503. &
Browser tests with hostile pages, other tabs, a second profile, raw requests, an occupied port and the back-forward cache. \\
\addlinespace
A site from the tunnel attacks the computer or phones home (A6) &
A content security policy and a connection allowlist that the site cannot weaken; a self-test before every visit; every redirect checked; the extension's own rules and a script in the page's world as a second layer. &
Blocked by the browser; E406 in a browser that would not block. &
About twenty kinds of requests, WebRTC in the page and in five kinds of frames, each also tried from an ordinary page as a control; the second layer alone. \\
\addlinespace
The wrong identity is accepted (A2, A6) &
A fingerprint in the link overrides everything; first contact must be chosen (E210 otherwise) or can be switched off; the first identity is pinned only after the edge proves that it holds the keys; no button to continue after a change. &
E201; the user must remove the pin by hand. &
Browser tests with an impostor edge, with and without a fingerprint in the link. \\
\bottomrule
\end{tabularx}
\end{table*}

Table~\ref{tab:worst} sums up the five cases we consider worst, with the tests that play them against the real code.

\section{Implementation}
\label{sec:impl}

The implementation has about \locRust{} lines of Rust in ten crates and \locJs{} lines of JavaScript for the Manifest~V3 extension, not counting blank lines and comments, under the Business Source License 1.1. It uses BoringTun~0.7.1 unmodified, wtransport~\versionWtransport{} with quinn~\versionQuinn{} for WebTransport, rustls~\versionRustls{} with aws-lc-rs~\versionAwslc{} for TLS, and the RustCrypto crates x-wing~\versionXwing{} and ml-kem~\versionMlkem{}. Each program runs a single thread, because handing small packets between threads cost more than it gained in our tests. The client is built for Windows~10 and~11 and for Linux, the server for Linux with systemd; an installer for each needs no administrator rights on the client. Its \testsRust{} unit and integration tests and the simulations of \S\ref{sec:stress} run in continuous integration on Linux and, for the client's crates, on Windows; 25 tests drive a real Chrome with the real extension, host, bridge and edge, one of them with a real interceptor between bridge and edge. Five fuzzing targets, one for each parser of outside input, ran for 0.3 to 10 million inputs each; the one crash they found, in an early version, was fixed.

\section{Evaluation}
\label{sec:eval}

\subsection{Method}

\paragraph{Testbed.} All measurements ran on one virtual machine with two cores of an Intel Xeon at 2.8\,GHz and 16\,GiB of memory, under Linux~6.18, with programs built by \rustcVersion{} in release mode. Client and server ran in two network namespaces. The machine's kernel lacks netem, the usual link emulator, so the link is our own emulator on two TUN devices: it delays each direction by half the round-trip time, drops packets independently with a set probability, limits the rate to 100\,Mbit/s and drops what would wait longer than 50\,ms. A direct link without delay or limit measures what the processor allows. Before anything else ran over it, 2,000 small UDP echoes per setting measured medians at most \linkOver\,ms and 99th percentiles at most \linkTail\,ms above the round-trip time that was set, and 100,000 echoes per setting measured losses of \linkLoss\,\% where 0.1, 1 and 5\,\% were set.

\paragraph{Candidates.} All candidates carry the same exchange: the client asks for a number of bytes and the server sends them. B1 is HTTPS: TLS~1.3 over the system's TCP. B2 is QUIC streams, as in HTTP/3; B2s is the same with 1,200-byte packets, as in \pqn. B3 is a classical VPN: BoringTun over UDP with a TUN device and the system's TCP. B4 and B5 are \pqn with X-Wing and with X-Wing-1024 (``\pqn'' and ``\pqn 1024'' in the tables). B1, B2, B4 and B5 use the same TLS library with X25519MLKEM768 only; B3 is classical. TCP and QUIC use CUBIC.

\paragraph{Repetitions and statistics.} A cold start is measured 1,000 times per cell (400 for B3, whose handshakes BoringTun limits to ten per second), a request on an open connection 10,000 times on the direct link and 500 times at 80\,ms, and a download for 10\,s in ten independent runs per cell. Run $i$ of every candidate meets the same sequence of drops, so we compute ratios of throughput run by run. For single events we report the median and a 95\,\% confidence interval for it from order statistics, which assumes nothing about the distribution; for downloads and their ratios, the mean of the runs with Student's 95\,\% interval; for a difference of two medians, a bootstrap interval. Processor time comes from the kernel's accounting of each process, memory from its peak resident set, and bytes on the wire from the interface counters. To measure many rotations in reasonable time, keys age eight times faster in the rotation experiment, which leaves the exchange itself unchanged; a long download and the endurance test use the real timing. Every single measurement, the scripts and the versions are in the artifact (see Open Science).

\subsection{Opening a Site}
\label{sec:cold}

\begin{table}[t]
\centering
\caption{Cold start: milliseconds from nothing to the first byte of an answer, median / 99th percentile of 1,000 starts per cell (400 for the VPN). The 95\,\% intervals of the medians reach at most 0.2\,ms to either side. The last column is the median at 150\,ms in round trips.}
\label{tab:cold}
\small
\begin{tabular}{@{}lrrrr@{}}
\toprule
Round trip & 20\,ms & 80\,ms & 150\,ms & RTTs \\
\midrule
HTTPS & 62.9 / 65 & 243.1 / 245 & 453.1 / 457 & 3.02 \\
QUIC & 43.0 / 47 & 163.1 / 166 & 303.4 / 307 & 2.02 \\
Classical VPN & 62.8 / 64 & 243.1 / 244 & 453.6 / 455 & 3.02 \\
\pqn & 127.4 / 132 & 490.5 / 497 & 908.8 / 917 & 6.06 \\
\pqn 1024 & 129.1 / 135 & 490.0 / 495 & 908.2 / 914 & 6.05 \\
\bottomrule
\end{tabular}
\end{table}

\begin{figure}[t]
\centering
\includegraphics[width=\columnwidth]{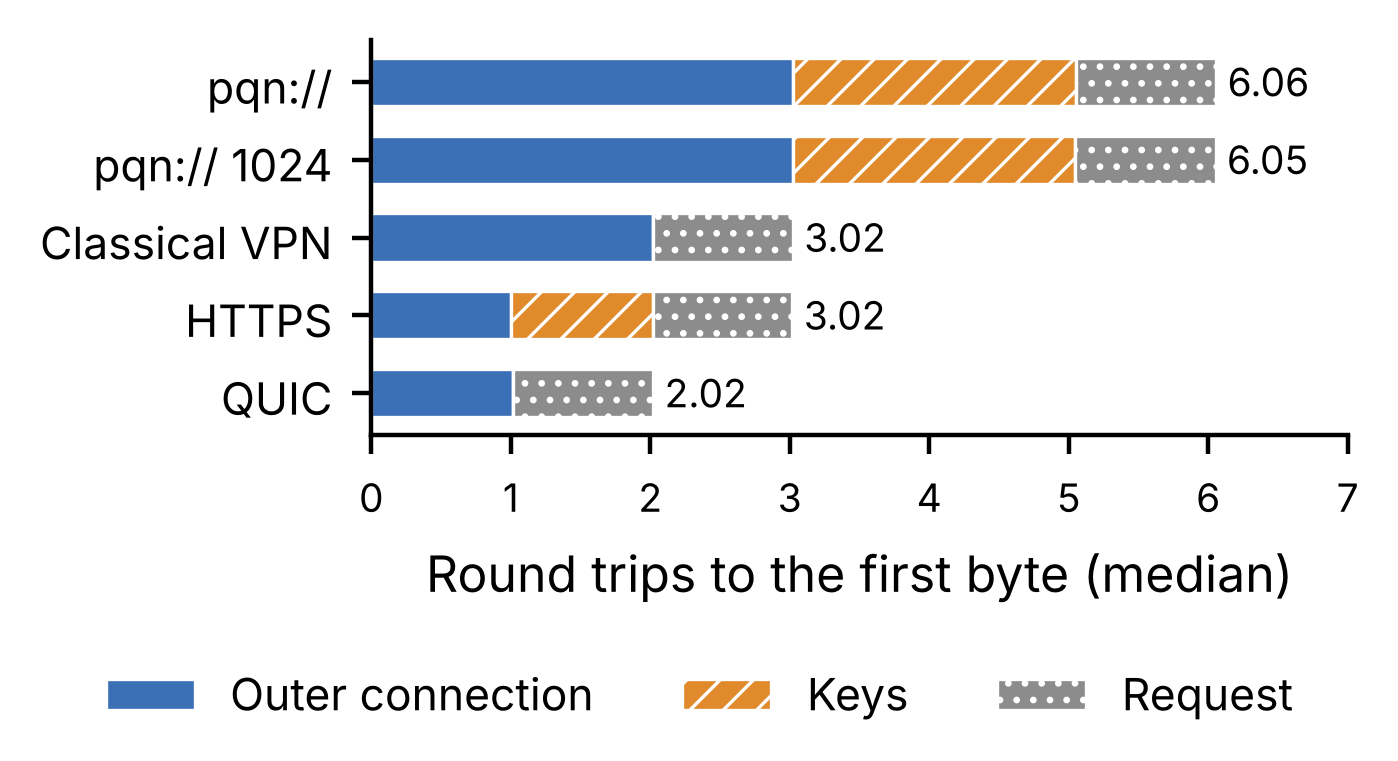}
\caption{Where the time of a cold start goes, in round trips on the 150\,ms link: medians of 1,000 cold starts per candidate (400 for the VPN), whose 95\,\% intervals are narrower than 0.01 round trips. QUIC and the VPN set up their keys within their first phase.}
\label{fig:phases}
\end{figure}

Table~\ref{tab:cold} and Figure~\ref{fig:phases} show the time from nothing to the first byte of an answer. \pqn needs \rttPqn{} round trips, against \rttTls{} for HTTPS and \rttQuic{} for QUIC. \phaseOuter{} of them go to the outer connection, as wtransport builds it: QUIC's handshake; the server's HTTP/3 settings, which it sends only once its own side of the handshake has finished and which the client must wait for; and the WebTransport request. \phaseKeys{} go to the key exchange and the tunnel handshake, and one to the request. The key file is fetched once per grant, on the consent page, and is not included. Two of these round trips are not inherent: a server can send its settings with its first flight, and the tunnel handshake could travel inside PQ-RESP.

Once the tunnel is open, a request costs what it costs elsewhere: on the direct link, the first byte of 1\,KiB arrives after \warmPqnDirect\,$\mu$s with \pqn against \warmTlsDirect\,$\mu$s with HTTPS and \warmVpnDirect\,$\mu$s with the VPN, and at 80\,ms round trip after \warmPqnEighty\,ms against \warmTlsEighty\,ms.

\subsection{Throughput and Cost}

\begin{table}[t]
\centering
\caption{Throughput of one download over the 100\,Mbit/s link with 40\,ms round trip, in Mbit/s: mean $\pm$ half-width of the 95\,\% interval over ten runs. Run $i$ of every candidate meets the same sequence of drops, so candidates can be compared run by run.}
\label{tab:throughput}
\small
\begin{tabular}{@{}lrrrr@{}}
\toprule
Loss & 0\,\% & 0.1\,\% & 1\,\% & 5\,\% \\
\midrule
HTTPS & 95.2 $\pm$ 0.1 & 16.5 $\pm$ 4.1 & 3.8 $\pm$ 0.6 & 1.07 $\pm$ 0.13 \\
QUIC & 93.2 $\pm$ 0.1 & 15.5 $\pm$ 3.6 & 4.0 $\pm$ 0.5 & 1.50 $\pm$ 0.07 \\
QUIC, 1,200\,B & 92.4 $\pm$ 0.1 & 13.0 $\pm$ 3.1 & 3.3 $\pm$ 0.4 & 1.25 $\pm$ 0.06 \\
Classical VPN & 90.9 $\pm$ 0.1 & 15.6 $\pm$ 3.8 & 3.6 $\pm$ 0.6 & 1.02 $\pm$ 0.12 \\
\pqn & 86.6 $\pm$ 0.1 & 11.4 $\pm$ 2.8 & 2.9 $\pm$ 0.4 & 1.07 $\pm$ 0.06 \\
\pqn 1024 & 86.6 $\pm$ 0.1 & 11.4 $\pm$ 2.8 & 2.9 $\pm$ 0.4 & 1.05 $\pm$ 0.07 \\
\bottomrule
\end{tabular}
\end{table}

Where nothing but the processor limits a download (Table~\ref{tab:cost}), \pqn is as fast as the classical VPN, at \tputPqnFree\,Gbit/s, and far slower than HTTPS over the kernel's TCP, at \tputTlsFree\,Gbit/s. A GiB costs \cpuPqn\,s of processor time at both ends together, close to the VPN's \cpuVpn\,s but \cpuTimes{} times what HTTPS needs: every byte is encrypted twice, by QUIC and by the tunnel, and crosses our stream layer in pieces of at most 1,100 bytes. Peak memory stays at \memPqnClient\,MiB.

\begin{table}[t]
\centering
\caption{Cost of one download. Throughput and processor time on the direct link, where nothing but the processor limits it; bytes on the wire beyond the payload, both directions together, on the 100\,Mbit/s link without loss. Mean $\pm$ half-width of the 95\,\% interval over ten runs; for the wire it is at most 0.15.}
\label{tab:cost}
\small
\begin{tabular}{@{}lrrrr@{}}
\toprule
 & Gbit/s & Client & Server & Wire \\
 &  & s/GiB & s/GiB & \% \\
\midrule
HTTPS & 17.7 $\pm$ 1.4 & 0.5 $\pm$ 0.1 & 0.5 $\pm$ 0.1 & 5.6 \\
QUIC & 6.0 $\pm$ 0.4 & 1.2 $\pm$ 0.1 & 1.4 $\pm$ 0.1 & 6.8 \\
Classical VPN & 1.05 $\pm$ 0.08 & 6.9 $\pm$ 0.4 & 5.8 $\pm$ 0.3 & 12.8 \\
\pqn & 1.08 $\pm$ 0.08 & 8.0 $\pm$ 0.6 & 5.7 $\pm$ 0.5 & 13.0 \\
\pqn 1024 & 1.18 $\pm$ 0.03 & 7.3 $\pm$ 0.2 & 5.1 $\pm$ 0.2 & 12.9 \\
\bottomrule
\end{tabular}
\end{table}

On the 100\,Mbit/s link (Table~\ref{tab:throughput}), \pqn delivers \tputPqnLink\,Mbit/s against \tputTlsLink\,Mbit/s for HTTPS, \tputCostLink\,\% less, and most of the difference is overhead on the wire. Loss costs more: at 0.1\,\% every candidate falls by a factor of \tputFallLow{} to \tputFallHigh, and \pqn keeps \ratioTlsLow\,\% of HTTPS's throughput (95\,\% interval \ratioTlsLowCi). QUIC with the same 1,200-byte packets (B2s) keeps \ratioSmall\,\% (\ratioSmallCi) of QUIC's, so the small packets explain about half of the gap. At 5\,\% loss, both are equally slow (\ratioTlsHigh\,\%, \ratioTlsHighCi).

\subsection{Key Exchange and Rotation}

\begin{table}[t]
\centering
\caption{Processor time of one key exchange, and of the KEM alone, in microseconds on one core: median / 99th percentile of 10,000 runs, the two suites taking turns.}
\label{tab:kem}
\small
\begin{tabular}{@{}lrr@{}}
\toprule
 & X-Wing & X-Wing-1024 \\
\midrule
Client: first message & 137 / 259 & 158 / 279 \\
Edge: reply & 300 / 547 & 319 / 532 \\
Client: reply read & 205 / 392 & 164 / 339 \\
Whole exchange & 656 / 1,176 & 642 / 1,004 \\
\midrule
Encapsulate & 82 / 141 & 96 / 195 \\
Decapsulate, keys ready & 91 / 159 & 69 / 144 \\
Decapsulate, keys from seed & 91 / 155 & 88 / 188 \\
\bottomrule
\end{tabular}
\end{table}

A complete exchange takes \kexPqn\,ms of processor time with X-Wing and \kexPqnXp\,ms with X-Wing-1024, client and edge together (Table~\ref{tab:kem}). The two suites cost about the same because the X-Wing crate expands its decapsulation key from the 32-byte seed at every decapsulation, while our X-Wing-1024 keeps the expanded key; the last two rows of the table separate the two effects. A rotation carries four messages, each behind a two-byte length: with a 22-byte origin, \kexBytes\,bytes with X-Wing and \kexBytesXp{} with X-Wing-1024 before the headers of the layers below, or about \kexRate\,bytes per second at the average epoch length of 102.5\,s.

\begin{table}[t]
\centering
\caption{Key rotations at 80\,ms round trip, with keys that age eight times faster than normal. Duration: median / 99th percentile. Gap: median of the longest gap between two arrivals of data, in the window of a rotation / in an equally long window without one; then the difference of the two medians with its 95\,\% interval (bootstrap). All times in milliseconds.}
\label{tab:rotation}
\small
\begin{tabular}{@{}l@{\hspace{8pt}}r@{\hspace{8pt}}r@{\hspace{8pt}}r@{\hspace{8pt}}r@{}}
\toprule
 & $n$ & Duration & Gap & Difference \\
\midrule
\multicolumn{5}{@{}l}{\emph{48 streams of 0.5\,Mbit/s, no loss}} \\
X-Wing & 688 & 163 / 166 & 5.3 / 5.3 & 0.0 [0.0, +0.1] \\
X-Wing-1024 & 688 & 163 / 165 & 5.3 / 5.3 & 0.0 [0.0, 0.0] \\
\multicolumn{5}{@{}l}{\emph{48 streams of 0.5\,Mbit/s, 1\,\% loss}} \\
X-Wing & 688 & 280 / 542 & 96.2 / 106.2 & $-$10.1 [$-$13.1, $-$8.0] \\
X-Wing-1024 & 688 & 327 / 641 & 96.9 / 106.6 & $-$9.7 [$-$11.2, $-$7.8] \\
\multicolumn{5}{@{}l}{\emph{8 downloads that fill the link, no loss}} \\
X-Wing & 148 & 309 / 430 & 12.9 / 12.6 & +0.3 [$-$1.1, +1.8] \\
X-Wing-1024 & 148 & 312 / 447 & 12.3 / 13.4 & $-$1.0 [$-$2.2, +0.2] \\
\bottomrule
\end{tabular}
\end{table}

At 80\,ms round trip, a rotation takes \rotDuration\,ms, little more than two round trips (Table~\ref{tab:rotation}), while data keeps flowing under the old keys. It hardly shows in the data: without loss, the median of the longest gap between two arrivals in the window of a rotation differs by \gapDiff\,ms from that in an equally long window without one, and the 95\,\% interval of the difference ends at \gapHigh\,ms. With 1\,\% loss the median around rotations is no longer than elsewhere; the 95th percentiles are \gapTail{} and \calmTail\,ms, a difference that our sample cannot tell from zero (interval \tailLow{} to \tailHigh\,ms). None of \rotTotal{} rotations in this and the endurance test broke a connection. With the real timing, a download at full speed on the 100\,Mbit/s link carried \traceNear\,Mbit/s in the seconds around its \traceRotations{} rotations and \traceFar\,Mbit/s otherwise; three other seconds picked at random are at least as slow in \traceShare\,\% of cases, so these few rotations show no effect, but they cannot exclude a small one.

\subsection{Interference, Stress and Endurance}
\label{sec:stress}

\begin{table}[t]
\centering
\caption{The interference tests and how each ends. Each plays the attack against the real code. All sixteen end as listed.}
\label{tab:attacks}
\small
\begin{tabular}{@{}lr@{}}
\toprule
What happens on the way & Outcome \\
\midrule
A proxy presents its own certificate & E101 \\
Only classical key exchange is offered & E102 \\
An accepted proxy passes every byte on & E103 \\
UDP is swallowed & E104, E107 \\
WebTransport is removed & E105 \\
Only the datagrams are removed & E106 \\
The suite in PQ-INIT is changed & E202, E203 \\
Any one byte of either message is changed & E202--E204 \\
The ends hold different previous roots & E204 \\
No rotation ever gets through & E301 \\
An exchange is delayed or repeated & ignored \\
A client asks for endless exchanges & slowed down \\
A client opens and cancels streams endlessly & memory bounded \\
\bottomrule
\end{tabular}
\end{table}

Table~\ref{tab:attacks} lists the interference tests; each plays an attack against the real code, and in none does a byte reach the site. In the E103 test, a relay that the client was made to accept passes every stream and datagram on unchanged; the client gets E103, the edge's sealed report names the edge's real certificate and the relay's address, the client's sealed answer reaches the edge, whose log reports a changed key file, and the site sees nothing. The same runs in a real Chrome, where the warning shows the facts from both ends. Random walks of \fsmWalks{} sessions for each end, with every error code in every state, and results for attempts that never ran, found no violation of the four properties of the failure state machine. The simulation of the epoch state machines covered \simSessions{} sessions and \simRotations{} rotations without a violation, and \simNetworks{} simulated networks with up to 30\,\% loss delivered \simBytes{} bytes, every one of them correct. In the endurance test, 64 sessions at a time ran with the real timing on a link with 80\,ms round trip and 5\,\% loss, half of them with a steady stream and half completely silent, for ten minutes with X-Wing and four with X-Wing-1024. They went through \soakRotations{} rotations, and none of them broke.

\paragraph{Extension and local program.} A control message from the extension to the bridge and back takes \nmSmall\,ms for 100 bytes and \nmLarge\,ms for 60,000 bytes (medians). Page data never takes this way.

\subsection{Which Part of the Cost Is Post-Quantum?}
\label{sec:pqcost}

\begin{table}[t]
\centering
\caption{What the post-quantum part costs. The hybrid is X-Wing inside and X25519MLKEM768 outside. Inside: the key exchange with each KEM. Key generation, encapsulation and decapsulation were measured in one loop of 10,000 rounds; one exchange performs one, three and three of them. The whole exchange is measured for X-Wing and, for the others, composed of their operations and the rest of the exchange, 103\,$\mu$s. Outside: cold starts with each TLS group as the only group, the groups taking turns; medians of 2,000, 1,000 and 300 starts, whose 95\,\% intervals reach at most 0.3\,ms to either side.}
\label{tab:pqcost}
\small
\begin{tabular}{@{}lrrr@{}}
\toprule
 & X25519 & ML-KEM-768 & Hybrid \\
\midrule
\multicolumn{4}{@{}l}{\emph{Inside: one key exchange}} \\
Key/ciphertext (B) & 32/32 & 1,184/1,088 & 1,216/1,120 \\
KEM operations ($\mu$s) & 363 & 94 & 552 \\
Whole exchange ($\mu$s) & 466 & 197 & 655 \\
Bytes per rotation & 650 & 6,122 & 6,282 \\
\multicolumn{4}{@{}l}{\emph{Outside: TLS cold start (ms)}} \\
HTTPS, direct link & 1.81 & 1.98 & 2.26 \\
HTTPS, 20\,ms & 62.03 & 62.07 & 62.36 \\
HTTPS, 150\,ms & 452.37 & 452.41 & 452.43 \\
QUIC, direct link & 5.63 & 5.91 & 6.49 \\
QUIC, 20\,ms & 42.56 & 42.61 & 42.85 \\
QUIC, 150\,ms & 302.74 & 302.59 & 302.56 \\
HTTPS bytes per start & 2,920 & 5,128 & 5,192 \\
\bottomrule
\end{tabular}
\end{table}

To tell the cost of post-quantum cryptography from that of the protocol, we repeated both key exchanges with X25519 alone and with ML-KEM-768 alone (Table~\ref{tab:pqcost}). These variants exist only in the benchmark; the programs contain no other suite or TLS group. Inside, we therefore composed the exchange for X25519 and ML-KEM-768 from their measured operations and the rest of X-Wing's exchange, which does not depend on the KEM. Outside, HTTPS and QUIC ran with each group as the only TLS group.

Inside, ML-KEM-768 is the cheaper half of X-Wing: its operations for one exchange take \pqKemM\,$\mu$s with its key kept ready, those of X25519 \pqKemX\,$\mu$s. An exchange would cost \pqExM\,$\mu$s with ML-KEM-768 alone and \pqExX\,$\mu$s with X25519 alone, against \pqExH\,$\mu$s with X-Wing. What post-quantum cryptography adds inside is bytes: \kexBytes{} per rotation instead of \pqBytesX. Outside, ML-KEM-768 alone costs no measurable time over X25519 (\pqMlTls\,ms more for HTTPS at 20\,ms, 95\,\% interval \pqMlTlsCi), while the hybrid group, which does both, costs \pqHybTls\,ms more there for HTTPS (\pqHybTlsCi) and \pqHybQuic\,ms more for QUIC (\pqHybQuicCi), and adds \pqTlsBytesH\ bytes to a handshake. No group adds a round trip, and at 150\,ms the three cannot be told apart.

Opening a site at 150\,ms thus takes \pqExtra\,ms longer with \pqn than with HTTPS, and three round trips account for \pqTrips\,ms of it (\pqTripShare\,\%). Were both layers to use X25519 alone, the outer handshake would save about \pqHybQuic\,ms, the exchange \pqInner\,ms and the larger messages \pqWire\,ms on the 100\,Mbit/s link: about \pqTotal\,ms in all, or \pqShare\,\% of the difference. The data path does not depend on the key exchange, so throughput and processor time per byte stay as they are.

\section{Lessons Learned}
\label{sec:lessons}

\paragraph{The price is round trips, not post-quantum cryptography.} Opening a site with \pqn takes \rttPqn{} round trips against \rttTls{} for HTTPS, which at a round trip of 150\,ms means \pqExtra\,ms more. Three extra round trips account for \pqTrips\,ms of this, post-quantum cryptography for about \pqTotal\,ms (\S\ref{sec:pqcost}). Once a site is open, a download over a 100\,Mbit/s link reaches \tputPqnLink\,Mbit/s against \tputTlsLink\,Mbit/s, a difference due mostly to the headers of the added layers, which do not depend on the key exchange. A key rotation costs \kexBytes\,bytes and \kexPqn\,ms of processor time, about \kexRate\,bytes per second, and hardly shows in the data. Two of the three extra round trips are not inherent (\S\ref{sec:cold}), so the gap to HTTPS can shrink to one.

\paragraph{The classical half is the costly half.} With our libraries, X25519 takes \pqKemX\,$\mu$s of an exchange and ML-KEM-768 \pqKemM\,$\mu$s, and ML-KEM-768 alone adds no measurable time to TLS; post-quantum cryptography costs bytes. We keep the hybrid as insurance against a flaw in a young standard, not because ML-KEM is slow.

\paragraph{Fail closed, bind the layers, and say what happened.} No program contains code for a classical or unencrypted connection, so there is no degraded mode to reach, and each of the sixteen interference tests ends in an error instead. Sealing both TLS exporters into the exchange costs 32 bytes in each message and lets the inner exchange notice an interceptor even when the outer layer accepts it. Once the inner exchange is authentic, telling both ends what each saw costs 50 bytes and one message on refusals only, and turns an error into a diagnosis: an operator learns from the first intercepted visitor whether to look at the key file or at the server's key.

\paragraph{The browser is a moving target.} Confinement rests on a header that Chrome honours only since version~152 and that older versions ignore without a word, so every visit starts with a self-test; and a later Chrome change broke two of our browser tests, though not the product.

\paragraph{A symbolic model needs help, and a bound.} Tamarin did not finish on our first model within 4\,GB of memory, but did once we added lemmas on where each secret comes from, fixed the order of open goals, and mixed the transcript into the first chaining key. For the chain, unbounded epoch and attempt counters let the prover unroll the retry loop forever; two epochs with two attempts each, with the argument that a public first root is the worst case, made every proof finish in minutes.

\section{Related Work}
\label{sec:related}

\begin{table*}[t]
\centering
\caption{Post-quantum channels compared. \emph{Key exchange} says how often it is repeated where the source says so. \emph{Classical fallback}: whether a connection can go on without post-quantum protection and without an error. Admin: administrator.}
\label{tab:related}
\footnotesize
\begin{tabularx}{\textwidth}{@{}>{\raggedright\arraybackslash}p{0.105\textwidth}>{\raggedright\arraybackslash}p{0.095\textwidth}>{\raggedright\arraybackslash}p{0.13\textwidth}>{\raggedright\arraybackslash}X>{\raggedright\arraybackslash}p{0.16\textwidth}>{\raggedright\arraybackslash}p{0.105\textwidth}>{\raggedright\arraybackslash}p{0.10\textwidth}@{}}
\toprule
System & Protects & Client needs & Key exchange & Peer identity & Classical fallback & Formal analysis \\
\midrule
Hybrid TLS~1.3~\cite{rfc10024} & one connection & a current browser & X25519MLKEM768, once per connection & web PKI with classical signatures; local roots accepted~\cite{durumeric2017} & yes, unnoticed & of TLS~1.3 itself~\cite{cremers2017} \\
\addlinespace
PQ-WireGuard~\cite{hulsing2021} & a machine & VPN software, admin rights & KEMs only (McEliece and a Saber variant), every 2\,min & static keys, exchanged beforehand & no & Tamarin and computational \\
\addlinespace
Rosenpass~\cite{rosenpass} & a machine & WireGuard and Rosenpass, admin rights & McEliece, Kyber and WireGuard's X25519, every 2\,min & static keys, exchanged beforehand & no: a random key on timeout & ProVerif \\
\addlinespace
PQConnect~\cite{bernstein2025} & a machine, all its applications & PQConnect, root & McEliece and NTRU Prime, each with X25519 & key hash in the server's DNS name & yes, to servers without it & Tamarin \\
\addlinespace
PQP2P~\cite{herrador2026} & two own devices & an app with a tunnel device, admin rights & X-Wing into WireGuard's pre-shared key, every 2\,min & pairing secret and safety number & no & none \\
\addlinespace
\pqn (this work) & one site in one tab & an extension and two programs, no admin rights & X25519MLKEM768 outside; X-Wing inside, every 95--110\,s & pinned hybrid keys; interception detected and reported to both ends & no & Tamarin: exchange and epoch chain \\
\bottomrule
\end{tabularx}
\end{table*}

\paragraph{Post-quantum channels.} Table~\ref{tab:related} compares \pqn with post-quantum channels that are deployed or specified in detail. Of these, Rosenpass~\cite{rosenpass} fails closed as \pqn does: when no new key arrives in time, it overwrites WireGuard's pre-shared key with a random one. Commercial VPN providers now add post-quantum key exchange, but trust stays with the provider~\cite{herrador2026}, and browser add-ons can send a whole browser through a provider's post-quantum exit~\cite{draco}; in both, the provider ends the tunnel and sees every destination. \pqn differs from all of these in what it protects: an address that an unmodified browser opens, with the tunnel ending at the site's own server, the outer TLS session bound into the inner exchange, and the page confined to its site. NoisePQC++~\cite{noisepqc} implements post-quantum and hybrid Noise patterns, and Holzinger et al.~\cite{holzinger2026} build VPNs over MASQUE, which, like our carrier, rides on HTTP/3.

\paragraph{Measurements of post-quantum TLS and QUIC.} Paquin et al.~\cite{paquin2020} measured post-quantum TLS handshakes in network namespaces, as we do, and found that loss above 3 to 5\,\% hurts algorithms that need many packets. Kempf et al.~\cite{kempf2024} integrated post-quantum algorithms into three QUIC implementations and found the larger handshake, not computation, to be the bottleneck. Montenegro et al.~\cite{montenegro2026} found that QUIC reduces the penalty of post-quantum handshakes compared with TLS, especially under loss; G\'omez-Cambronero et al.~\cite{gomez2026} found the TLS handshake itself almost independent of the key exchange group; Rahul et al.~\cite{rahul2026quic} and Tolokoum et al.~\cite{tolokoum2026} explain extra round trips by QUIC's amplification limit and the size of the first flights. Our comparison of TLS groups agrees: with a small certificate, ML-KEM-768 costs neither measurable time nor a round trip over X25519. These works measure the handshakes of standard protocols; we measure a complete tunnel, its rotations and its throughput, and find its cost in its round trips.

\paragraph{Formal analyses.} PQ-WireGuard was analysed in Tamarin and computationally~\cite{hulsing2021}, Rosenpass in ProVerif~\cite{rosenpass}, PQConnect in Tamarin~\cite{bernstein2025}, and the patterns of Post-Quantum Noise computationally, in the fACCE model~\cite{angel2022}; TLS~1.3 has a comprehensive symbolic analysis~\cite{cremers2017}. KEMTLS~\cite{kemtls} authenticates by KEMs, as our exchange does. Our model considers an adversary who breaks either half of X-Wing, and an outer TLS session bound into the exchange.

\paragraph{Interception and confinement.} Durumeric et al.~\cite{durumeric2017} measured how often and how badly products end TLS on the way. Channel bindings~\cite{rfc9266} tie an authentication to a TLS session; we use one to detect a second session. HTTP public key pinning let a site ask browsers to report pin failures to an address of its choosing~\cite{rfc7469}; such a report came from the browser alone, after the fact, unauthenticated, and only when a pin failed. E103's reports come from both ends, before any data flows, each authenticated by the exchange, and include what only the server can know: its real certificate and the interceptor's address. The connection allowlist~\cite{allowlist} is the browser mechanism that lets us confine pages from loopback.

\section{Limitations}
\label{sec:limits}

\paragraph{Assurance.} Nobody outside the project has reviewed the protocol or the code. The models are symbolic, cover two consecutive epochs with two attempts each and not time, show runs of the chain only without retries and data, and do not cover the implementation; the simulation, the random walks and the tests cover these only as far as they reach (\S\ref{sec:model}). X-Wing-1024 has no specification or review outside our documents, and neither RustCrypto crate has been audited. The software was written with substantial help from an AI system (see AI Use).

\paragraph{Measurements.} All measurements come from one two-core virtual machine with an emulated link; a real path has jitter, reordering and other queues. The client's crates pass their tests on Windows in continuous integration, and the 22 browser tests of version~0.1 passed with the Windows programs under Wine, in a build that tolerates two socket options that Wine lacks; the three tests added since have run on Linux only. On 26~December 2026 we also ran version~0.2.1 between a rented VPS and a desktop PC with Windows~10, over the public internet: the demo site opened in Chrome on Windows, where all six of its attempts to reach something beside its own site, WebRTC included, were blocked; keys rotated on schedule, first contact and strict mode behaved as specified, and in a drill with an interceptor the visitor was stopped with E103 and the server logged the report. Rotation, first contact, strict mode and the interception page were checked there with the Linux client under WSL. That run found two defects, both fixed in the repository after the commit named below: the bridge's sandbox hid the DNS settings of WSL, so no site opened there, and the demo page never reported its WebRTC attempt, although it was blocked. It was a test of function: apart from a single 10\,MB download, which took 1.2\,s, we have not measured speed on real Windows hardware or over a real path. The exchanges with X25519 alone and ML-KEM-768 alone are composed of measured parts, not measured whole, because the programs contain no such suites, and which half of a hybrid costs more depends on the libraries.

\paragraph{Deployment.} Networks that block UDP port 443 get E104; by design there is no fallback to TCP. The address bar shows the loopback name, not \pqn; cookies, WebSockets and workers do not yet work on \pqn pages; the extension must be loaded in developer mode and the programs are not signed. At first contact without a fingerprint in the link, only the web PKI vouches for the key file; the visitor has to choose this weaker mode. The visitor's half of an E103 report can be forged by anyone who plays a visitor, so an operator should weigh reports, not trust one. The static host learns who looks up a site's key file, and the edge sees its visitors' addresses: this is not an anonymity tool. We have not studied whether non-experts understand the consent page.

\section{Conclusion}

Hybrid TLS protects the key exchange of most web traffic, but not against fallback, trusted interceptors, long-lived keys or pages that phone home. \pqn shows that a site's operator can add these protections for its own visitors with one server and a static key file, and that visitors need only a browser extension and two programs that need no administrator rights. An interceptor that the visitor's computer was made to trust is not only stopped before one byte of the page moves, but described to both ends, with what each of them saw. The price is three extra round trips when a site is opened, \tputCostLink\,\% of the throughput of a 100\,Mbit/s link without loss and more with loss, and the processor time of a classical VPN. Post-quantum cryptography is the smallest part of it: about \pqTotal\,ms when a site is opened, and nothing once it is open. Removing the two avoidable round trips, measurements on real networks and an outside review of the protocol come next.

\subsection*{Ethical Considerations}
This work involved no human subjects and no data about people. All experiments ran on our own virtual machine, in network namespaces without access to the Internet. The interference tests attack only our own programs. We found no vulnerability in third-party software that would require disclosure.

\subsection*{Open Science}
The source code, the protocol specification, the threat model, the two Tamarin models, the benchmark scripts with every single measurement of this paper and the installers are public at \url{https://github.com/PacifAIst/postqnet} (commit \texttt{f9cd480}), under the Business Source License 1.1. Everyone may read, change and share them, and use them for every purpose other than production, such as repeating our measurements. Production use is free for up to five users, and each version moves to the Apache License 2.0 four years after its publication.

\subsection*{AI Use}
AI-based tools (Claude, by Anthropic) were used under the author's direction to design and implement the software, run the experiments, write the formal model and draft this paper. The author defined the goals and requirements, reviewed the results, and takes full responsibility for the content.

\renewcommand{\bibfont}{\footnotesize\raggedright}
\setlength{\bibsep}{2.5pt}
\bibliographystyle{plainnat}
\bibliography{refs}

\begin{thebibliography}{37}
\providecommand{\natexlab}[1]{#1}
\providecommand{\url}[1]{\texttt{#1}}
\expandafter\ifx\csname urlstyle\endcsname\relax
  \providecommand{\doi}[1]{doi: #1}\else
  \providecommand{\doi}{doi: \begingroup \urlstyle{rm}\Url}\fi

\bibitem[Ahmed et~al.(2026)Ahmed, Gangopadhyay, and Zhang]{noisepqc}
Nadeem Ahmed, Aryya Gangopadhyay, and Lei Zhang.
\newblock {NoisePQC++}: A unified {NIST}-compliant {PQC} and hybrid-{PQC}
  implementation of the noise protocol.
\newblock arXiv:2608.00954, 2026.

\bibitem[Angel et~al.(2022)Angel, Dowling, H{\"u}lsing, Schwabe, and
  Weber]{angel2022}
Yawning Angel, Benjamin Dowling, Andreas H{\"u}lsing, Peter Schwabe, and
  Florian Weber.
\newblock Post quantum noise.
\newblock In \emph{ACM SIGSAC Conference on Computer and Communications
  Security (CCS)}, pages 97--109, 2022.
\newblock \doi{10.1145/3548606.3560577}.

\bibitem[Barbosa et~al.(2024)Barbosa, Connolly, Duarte, Kaiser, Schwabe,
  Varner, and Westerbaan]{xwing}
Manuel Barbosa, Deirdre Connolly, Jo{\~a}o~Diogo Duarte, Aaron Kaiser, Peter
  Schwabe, Karolin Varner, and Bas Westerbaan.
\newblock {X-Wing}: The hybrid {KEM} you've been looking for.
\newblock \emph{IACR Communications in Cryptology}, 1\penalty0 (1), 2024.
\newblock \doi{10.62056/a3qj89n4e}.

\bibitem[Bernstein et~al.(2025)Bernstein, Lange, Levin, and
  Yang]{bernstein2025}
Daniel~J. Bernstein, Tanja Lange, Jonathan Levin, and Bo-Yin Yang.
\newblock {PQConnect}: Automated post-quantum end-to-end tunnels.
\newblock In \emph{Network and Distributed System Security Symposium (NDSS)},
  2025.
\newblock \doi{10.14722/ndss.2025.241879}.

\bibitem[Bishop(2022)]{rfc9114}
Mike Bishop.
\newblock {HTTP/3}.
\newblock RFC 9114, 2022.

\bibitem[{Chrome for Developers}(2026{\natexlab{a}})]{allowlistchrome}
{Chrome for Developers}.
\newblock Connection allowlists: Secure your web application's network access.
\newblock
  \url{https://developer.chrome.com/blog/connection-allowlist-announcement},
  2026{\natexlab{a}}.
\newblock Accessed 2026-12-24.

\bibitem[{Chrome for Developers}(2026{\natexlab{b}})]{nativemessaging}
{Chrome for Developers}.
\newblock Native messaging.
\newblock
  \url{https://developer.chrome.com/docs/extensions/develop/concepts/native-messaging},
  2026{\natexlab{b}}.
\newblock Accessed 2026-12-24.

\bibitem[{Cloudflare}(2026{\natexlab{a}})]{boringtun}
{Cloudflare}.
\newblock {BoringTun}.
\newblock Version 0.7.1, \url{https://github.com/cloudflare/boringtun},
  2026{\natexlab{a}}.
\newblock Accessed 2026-12-24.

\bibitem[{Cloudflare}(2026{\natexlab{b}})]{radar2026}
{Cloudflare}.
\newblock A year in milliseconds: 2026 {Radar} year in review.
\newblock \url{https://blog.cloudflare.com/radar-2026-year-in-review/},
  2026{\natexlab{b}}.
\newblock Accessed 2026-12-24.

\bibitem[Connolly et~al.(2026)Connolly, Schwabe, and Westerbaan]{xwingdraft}
Deirdre Connolly, Peter Schwabe, and Bas Westerbaan.
\newblock {X-Wing}: General-purpose hybrid post-quantum {KEM}.
\newblock Internet-Draft draft-connolly-cfrg-xwing-kem-11, 2026.

\bibitem[Cremers et~al.(2017)Cremers, Horvat, Hoyland, Scott, and van~der
  Merwe]{cremers2017}
Cas Cremers, Marko Horvat, Jonathan Hoyland, Sam Scott, and Thyla van~der
  Merwe.
\newblock A comprehensive symbolic analysis of {TLS} 1.3.
\newblock In \emph{ACM SIGSAC Conference on Computer and Communications
  Security (CCS)}, pages 1773--1788, 2017.
\newblock \doi{10.1145/3133956.3134063}.

\bibitem[Donenfeld(2017)]{wireguard}
Jason~A. Donenfeld.
\newblock {WireGuard}: Next generation kernel network tunnel.
\newblock In \emph{Network and Distributed System Security Symposium (NDSS)},
  2017.
\newblock \doi{10.14722/ndss.2017.23160}.

\bibitem[Durumeric et~al.(2017)Durumeric, Ma, Springall, Barnes, Sullivan,
  Bursztein, Bailey, Halderman, and Paxson]{durumeric2017}
Zakir Durumeric, Zane Ma, Drew Springall, Richard Barnes, Nick Sullivan, Elie
  Bursztein, Michael Bailey, J.~Alex Halderman, and Vern Paxson.
\newblock The security impact of {HTTPS} interception.
\newblock In \emph{Network and Distributed System Security Symposium (NDSS)},
  2017.
\newblock \doi{10.14722/ndss.2017.23456}.

\bibitem[Evans et~al.(2015)Evans, Palmer, and Sleevi]{rfc7469}
Chris Evans, Chris Palmer, and Ryan Sleevi.
\newblock Public key pinning extension for {HTTP}.
\newblock RFC 7469, 2015.

\bibitem[Frindell et~al.(2026)Frindell, Kinnear, and Vasiliev]{webtransport}
Alan Frindell, Eric Kinnear, and Victor Vasiliev.
\newblock {WebTransport} over {HTTP/3}.
\newblock Internet-Draft draft-ietf-webtrans-http3, work in progress, 2026.

\bibitem[G{\'o}mez-Cambronero et~al.(2026)G{\'o}mez-Cambronero, Munteanu, and
  Gonz{\'a}lez-Tablas]{gomez2026}
David G{\'o}mez-Cambronero, Daniel Munteanu, and Ana~I. Gonz{\'a}lez-Tablas.
\newblock Layered performance analysis of {TLS} 1.3 handshakes: Classical,
  hybrid, and pure post-quantum key exchange.
\newblock arXiv:2603.11006, 2026.

\bibitem[Herrador(2026)]{herrador2026}
Manuel Herrador.
\newblock Removing the last trusted server: Self-hosted {VPNs} with live
  post-quantum rekeying through {NATs}.
\newblock arXiv:2612.18453, 2026.

\bibitem[Holzinger et~al.(2026)Holzinger, Steger, Haden, Petri,
  Gallenm{\"u}ller, and Carle]{holzinger2026}
Kilian Holzinger, Lion Steger, Michael Haden, Daniel Petri, Sebastian
  Gallenm{\"u}ller, and Georg Carle.
\newblock Reliable virtual private networks with {MASQUE}.
\newblock In \emph{Applied Networking Research Workshop (ANRW)}, pages 89--95,
  2026.
\newblock \doi{10.1145/3822163.3827940}.

\bibitem[H{\"u}lsing et~al.(2021)H{\"u}lsing, Ning, Schwabe, Weber, and
  Zimmermann]{hulsing2021}
Andreas H{\"u}lsing, Kai-Chun Ning, Peter Schwabe, Fiona~Johanna Weber, and
  Philip~R. Zimmermann.
\newblock Post-quantum {WireGuard}.
\newblock In \emph{IEEE Symposium on Security and Privacy (SP)}, pages
  304--321, 2021.
\newblock \doi{10.1109/SP40001.2021.00030}.

\bibitem[Iyengar and Swett(2021)]{rfc9002}
Jana Iyengar and Ian Swett.
\newblock {QUIC} loss detection and congestion control.
\newblock RFC 9002, 2021.

\bibitem[Iyengar and Thomson(2021)]{rfc9000}
Jana Iyengar and Martin Thomson.
\newblock {QUIC}: A {UDP}-based multiplexed and secure transport.
\newblock RFC 9000, 2021.

\bibitem[Kempf et~al.(2024)Kempf, Gauder, Jaeger, Zirngibl, and
  Carle]{kempf2024}
Marcel Kempf, Nikolas Gauder, Benedikt Jaeger, Johannes Zirngibl, and Georg
  Carle.
\newblock A quantum of {QUIC}: Dissecting cryptography with post-quantum
  insights.
\newblock In \emph{IFIP Networking Conference}, pages 195--203, 2024.
\newblock \doi{10.23919/IFIPNetworking62109.2024.10619916}.

\bibitem[Kwiatkowski et~al.(2026)Kwiatkowski, Kampanakis, Westerbaan, and
  Stebila]{rfc10024}
Kris Kwiatkowski, Panos Kampanakis, Bas Westerbaan, and Douglas Stebila.
\newblock Post-quantum traditional ({PQ/T}) hybrid key agreement mechanisms for
  {TLS} 1.3.
\newblock RFC 10024, 2026.

\bibitem[Meier et~al.(2013)Meier, Schmidt, Cremers, and Basin]{tamarin}
Simon Meier, Benedikt Schmidt, Cas Cremers, and David Basin.
\newblock The {TAMARIN} prover for the symbolic analysis of security protocols.
\newblock In \emph{Computer Aided Verification (CAV)}, volume 8044 of
  \emph{LNCS}, pages 696--701, 2013.
\newblock \doi{10.1007/978-3-642-39799-8_48}.

\bibitem[Montenegro et~al.(2026)Montenegro, Rios, and Bonilla]{montenegro2026}
Jos{\'e}~A. Montenegro, Ruben Rios, and Javier Bonilla.
\newblock Comparative analysis of post-quantum handshake performance in {QUIC}
  and {TLS} protocols.
\newblock \emph{Computer Networks}, 275:\penalty0 111957, 2026.
\newblock \doi{10.1016/j.comnet.2025.111957}.

\bibitem[{National Institute of Standards and Technology}(2024)]{fips203}
{National Institute of Standards and Technology}.
\newblock Module-lattice-based key-encapsulation mechanism standard.
\newblock Federal Information Processing Standards Publication 203, U.S.
  Department of Commerce, 2024.

\bibitem[Paquin et~al.(2020)Paquin, Stebila, and Tamvada]{paquin2020}
Christian Paquin, Douglas Stebila, and Goutam Tamvada.
\newblock Benchmarking post-quantum cryptography in {TLS}.
\newblock In \emph{Post-Quantum Cryptography (PQCrypto)}, volume 12100 of
  \emph{LNCS}, pages 72--91, 2020.
\newblock \doi{10.1007/978-3-030-44223-1_5}.

\bibitem[Pauly et~al.(2022)Pauly, Kinnear, and Schinazi]{rfc9221}
Tommy Pauly, Eric Kinnear, and David Schinazi.
\newblock An unreliable datagram extension to {QUIC}.
\newblock RFC 9221, 2022.

\bibitem[Perrin(2018)]{noise}
Trevor Perrin.
\newblock The {Noise} protocol framework.
\newblock Revision 34, \url{https://noiseprotocol.org/noise.html}, 2018.

\bibitem[Rahul et~al.(2026)Rahul, Hanawal, Kulkarni, and Reddy]{rahul2026quic}
Rahul, Manjesh~K. Hanawal, Sameer~G. Kulkarni, and K.~Tirumaleswar Reddy.
\newblock {PQC} migration: End-to-end performance profiling of quantum
  cryptographic algorithms in {QUIC}.
\newblock arXiv:2612.10400, 2026.

\bibitem[Rescorla(2018)]{rfc8446}
Eric Rescorla.
\newblock The transport layer security ({TLS}) protocol version 1.3.
\newblock RFC 8446, 2018.

\bibitem[Schwabe et~al.(2020)Schwabe, Stebila, and Wiggers]{kemtls}
Peter Schwabe, Douglas Stebila, and Thom Wiggers.
\newblock Post-quantum {TLS} without handshake signatures.
\newblock In \emph{ACM SIGSAC Conference on Computer and Communications
  Security (CCS)}, pages 1461--1480, 2020.
\newblock \doi{10.1145/3372297.3423350}.

\bibitem[Tolokoum et~al.(2026)Tolokoum, Mbezoa, and Kalachi]{tolokoum2026}
David~Rive Tolokoum, Yve~Bruno Mbezoa, and Herve~Tale Kalachi.
\newblock Predicting transport-induced latency thresholds in post-quantum {TLS}
  1.3 and {QUIC} handshakes.
\newblock arXiv:2612.12600, 2026.

\bibitem[{URSA Mobile}(2026)]{draco}
{URSA Mobile}.
\newblock Draco --- post-quantum {VPN}.
\newblock Firefox add-on,
  \url{https://addons.mozilla.org/firefox/addon/draco-post-quantum-vpn/}, 2026.
\newblock Accessed 2026-12-24.

\bibitem[Varner et~al.(2026)Varner, Lipp, Zaeske, Schmidt, and Dua]{rosenpass}
Karolin Varner, Benjamin Lipp, Wanja Zaeske, Lisa Schmidt, and Prabhpreet Dua.
\newblock Rosenpass.
\newblock Protocol whitepaper, version 9e72f1e of 2026-10-19,
  \url{https://rosenpass.eu/whitepaper.pdf}, 2026.

\bibitem[{Web Platform Incubator Community Group}(2026)]{allowlist}
{Web Platform Incubator Community Group}.
\newblock Connection allowlists.
\newblock \url{https://wicg.github.io/connection-allowlists/}, 2026.
\newblock Accessed 2026-12-24.

\bibitem[Whited(2022)]{rfc9266}
Sam Whited.
\newblock Channel bindings for {TLS} 1.3.
\newblock RFC 9266, 2022.

\end{thebibliography}

\end{document}